\documentclass[%
 aip,
 amsmath,amssymb,
 reprint,%
]{revtex4-1}

\usepackage{graphicx}
\usepackage{dcolumn}
\usepackage{bm}

\usepackage[utf8]{inputenc}
\usepackage[T1]{fontenc}
\usepackage{mathptmx}
\usepackage{etoolbox}
\usepackage{siunitx}
\usepackage{braket}
\usepackage{comment}
\usepackage{bbm}
\usepackage{xcolor}
\usepackage[shortcuts]{extdash}

\makeatletter
\def\@email#1#2{%
 \endgroup
 \patchcmd{\titleblock@produce}
  {\frontmatter@RRAPformat}
  {\frontmatter@RRAPformat{\produce@RRAP{*#1\href{mailto:#2}{#2}}}\frontmatter@RRAPformat}
  {}{}
}%
\makeatother
\usepackage[
    colorlinks=false,
    pdfborder={0 0 1},
    citebordercolor={0 1 0},   
    linkbordercolor={1 0 0}      
]{hyperref}
\begin{document}

\preprint{}

\title[Magnon squeezing enabled by dynamically unstable magnon-photon interaction]{Magnon squeezing by dynamically unstable magnon-photon interaction}
\author{Barbara Tabea Meese}
\email{barbara.meese@tuwien.ac.at}
\author{Carlos Gonzalez-Ballestero}
\email{carlos.gonzalez-ballestero@tuwien.ac.at}
\affiliation{ 
Institute for Theoretical Physics and Vienna Center for Quantum Science and Technology, Vienna University of Technology, A-1040 Vienna, Austria
}

\date{\today}

\begin{abstract}
In cavity magnonics, ferromagnetic magnons interact strongly and linearly with resonant microwave photons. Here, we show that aligning the cavity and bias magnetic fields parallel to each other unlocks a qualitatively different regime, in which the magnon-photon interaction is intrinsically nonlinear.  
We first focus on low-asymmetry magnets (e.g. spheres) where this magnon-photon interaction is of the dispersive type. We show how, by strongly driving the magnon mode, this interaction can be  converted into an effective strong linear coupling where -- in stark contrast to conventional cavity magnonics -- particle-nonconserving processes become dynamically relevant. We then explore the three-wave-mixing interaction arising in anisotropic magnets, using an ellipsoid as representative geometry. In this case, by driving the cavity mode this interaction is converted into a single-mode magnon squeezing Hamiltonian. For both sphere and ellipsoid, we propose a route to prepare squeezed magnon states by driving the system into a dynamically unstable regime. This route has never been explored in magnonics and in principle enables reaching extreme values of squeezing. The instability-based squeezing is robust against temperature, surviving even at a few Kelvin.
Our results establish nonlinear magnon-photon interactions as a new resource for coherent quantum-state preparation and control in cavity magnonics.
\end{abstract}

\maketitle

\section{Introduction}

Quantum magnonics aims at incorporating magnons -- spin waves in ferromagnetic materials -- in hybrid quantum platforms ~\cite{Lachance-QuirionAppPhysEx2019,YuanPhysRep2022,ChumakIEEE2022,SerhaAPLMat2026}. 
In this endeavor, microwave cavities have become a core tool to study magnons in the quantum regime ~\cite{HarderJoAppPhys2021,ZareRameshtiPR2022}. The strong  coupling between photons and homogeneous magnon modes, enabled both by the small photon mode volume and by the collective spin-enhanced interaction, facilitates efficient control and measurement of magnons~\cite{SoykalPRL2010,HueblPRL2013,GoryachevPRAppl2014,PanPRAppl2023,YangPRL2024,SongNatComm2025,TrevillianIEEE2026,LiArxiv2026}.  
Current cavity magnonics experiments involve a cavity mode whose field is transverse, i.e., it lies on the plane in which the dynamic magnetization oscillates. Since cavity and magnon frequencies remain much larger than their coupling rate, the resulting linear interaction is approximated by a particle-conserving term, $\left(\hat{m}+\hat{m}^\dagger\right)\left(\hat{a}+\hat{a}^\dagger\right)\approx \hat{a}\hat{m}^\dagger+\text{h.c.}$ where $\hat{a}$ and $\hat{m}$ are the cavity and magnon ladder operators. 
This interaction is ultimately classical, since the time evolution it generates does not create non-classical features ~\cite{Xiang-binPRA2002}.  
For this reason quantum state preparation methods in cavity magnonics have so-far required an additional nonlinear component ~\cite{WangPRB2016,LiPRL2018,SharmaPRB2021,HuangAnnalDPhys2023,HouPRA2024,WangJoPA2025,BaiChiPhysB2026}, usually a superconducting qubit ~\cite{TabuchiScience2015,WolskiPRL2020,Lachance-QuirionScience2020,SharmaJoPMat2022,KounalakisPRL2022,XuPRL2023,KounalakisPRB2023,RoemlingPRL2023,XuQuantumScience2024,WengNatComm2026}.

In this work we propose a new cavity magnonics paradigm, where the cavity modal field is \emph{longitudinal}, i.e., perpendicular to the plane of magnetization oscillation. 
This is the quantum analogue of a parametric driving field ~\cite{BracherPhysRep2017,mycroftarxiv2026,LiNatComm2026,BruehlmannPRB2026,SerhaScieAdv2026} and results in a non-linear magnon-photon interaction. 
To explore the basic physical phenomena enabled by it, we consider two toy-model geometries as a case study: spheres, for which the interaction is dispersive $\sim (\hat{a}+\hat{a}^\dagger)\hat{m}^\dagger\hat{m}$, and ellipsoids as an example of anisotropic shapes, for which the dominant interaction is of the three-wave mixing type, $\hat{a}^\dagger\hat{m}^2+\text{h.c.}$ For both cases we show that, by properly driving the magnon or the cavity, we obtain effective linear Hamiltonians containing non-negligible terms of the single- and two-mode squeezing kind, i.e., $\sim\hat{m}^2+\text{h.c.}$ and $\sim\hat{m}\hat{a}+\text{h.c.}$ respectively, which are known to generate non-classical states under time evolution~\cite{Walls2025,RoemlingPRB2024}. We propose a route  to exploit these terms to prepare highly squeezed magnon states, namely to drive the system into a dynamically unstable regime.
The nonlinear magnon-photon interaction proposed in this work is of the same type as those predicted for magnons and low-frequency acoustic modes~\cite{ZhangScieAdv2016,Gonzalez-BallesteroPRB2020,Gonzalez-BallesteroPRL2020,PottsPRX2021} or resonant circuits ~\cite{XuPRB2025}. 
Our work establishes this interaction as a powerful tool also for magnons coupled to high-frequency (GHz) electromagnetic modes, paving the way to quantum state preparation and control in cavity magnonics with e.g. magnetic films or disks without the need for auxiliary nonlinear systems.
\begin{figure}
    \centering
    \includegraphics[width=\columnwidth]{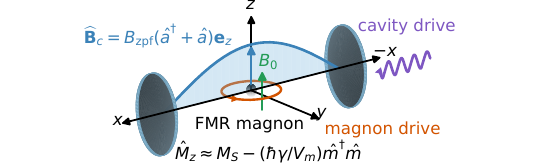}
    \caption{Sketch of the system under study: A ferromagnetic sphere or ellipsoid magnetized along the $z$-direction is placed at the center of a microwave cavity. Contrary to usual configurations, the cavity modal field (blue) is aligned parallel to the static magnetization. This results in a nonlinear cavity-magnon interaction. A transverse magnon drive (orange) or a cavity drive (purple) can be used to control the interaction.
    }
    \label{fig:setup}
\end{figure}
This article is organized as follows. In Sec.~\ref{sec:Hamiltonian} we define the system and the master equation governing its dynamics. In Sec.~\ref{sec:sphere} we study the case of a ferromagnetic sphere.  Firstly,  in Sec.~\ref{sec:linearization} we linearize the respective Hamiltonian and study the behaviour of the  classical magnon amplitudes in the steady state. We show here that a regime in which particle non-conserving terms are not negligible can be reached. Secondly, we show how this can be used to create magnon squeezing by instability in Sec.~\ref{sec:applic}. In Sec.~\ref{sec:ellipsoid} we focus on the case of a ferromagnetic ellipsoid. We show how a similar linearization procedure (Sec.~\ref{sec: RWA})  leads to single mode magnon squeezing terms in the Hamiltonian. In Sec.~\ref{sec: single mode squeezing} we show again how this can be used to implement a protocol for magnon squeezing through dynamical instability. Finally, our conclusions are presented in Sec.~\ref{sec:outlook}. 

 \section{\label{sec:Hamiltonian}System and Hamiltonian}
The physical system under study is depicted in Fig.~\ref{fig:setup}. We consider a ferromagnetic ellipsoid whose axes are aligned with the Cartesian axes, with saturation magnetization $M_S$, and with volume $V_m$~\footnote{We remark that the ellipsoidal magnet geometry is not necessary, but rather chosen as a toy-model system to explore the relevant physics in an analytically simple way.}. A static magnetic field $\mathbf{B}_0=B_0 \mathbf{e}_z$ is applied to saturate the magnetization of the ellipsoid in the $z$-direction. The ellipsoid is placed in a single-mode microwave cavity with frequency $\omega_c$ and mode volume $V_c$. The magnetic field of the cavity mode at the ellipsoid lies along the $z$-direction and is given by the operator $\Hat{\mathbf{B}}_c = B_\mathrm{zpf} (\hat{a}^\dagger + \hat{a}) \mathbf{e}_z$. Here $B_\mathrm{zpf}$ is the zero-point field amplitude and $\hat{a}^\dagger$ $(\hat{a})$ are the cavity creation (annihilation) operators. This differs from the usual cavity magnonics set-up where the magnetic field mode is perpendicular to $B_0$.
Both the magnon and the cavity may be subjected to a drive depending on the type of effective magnon-photon interaction that one wants to engineer. 
The system Hamiltonian is 
\begin{align}
    \hat{H}_S= \hat{H}_m + \hat{H}_{c} + \hat{H}_\mathrm{int} + \hat{H}_{\mathrm{drive}} \,.  \label{eq:intHamiltonian}
\end{align}
The first two terms describing the magnon and cavity Hamiltonian, the third term their interaction, and the fourth term the cavity and magnon drives. Let us describe all these terms separately.

The magnon Hamiltonian is written as the Hamiltonian of the single Kittel magnon mode, 
\begin{align}
    \hat{H}_m = \hbar  \omega_m \hat{m}^\dagger \hat{m} + \hbar K \hat{m}^{\dagger 2} \hat{m}^2 \label{eq:H_m}  \, , 
\end{align}
with magnon creation (annihilation) operators $\hat{m}^\dagger$ $(\hat{m})$ and frequency $\omega_m$ and Kerr coefficient $K$ ~\cite{ZhangScieChiPhys2019}. The magnon frequency is given as $\omega_m =|\gamma|\sqrt{H_x H_y} $ with $\gamma$ the gyromagnetic ratio and effective magnetic field components 
\begin{align}
H_x &=
B_0
+\mu_0 M_S(N_x-N_z) + H_\mathrm{an} \, , \label{eq:effective fieldsx} \\
H_y &=
B_0
+\mu_0 M_S(N_y-N_z) + H_\mathrm{an}\, . \label{eq:effective fieldsy}
\end{align}
The demagnetization factors $N_j$ are determined by the shape of  the ellipsoid. The 
magnetocrystalline anisotropy contribution $H_\mathrm{an}$  
is small compared to the static and demagnetization fields and we will neglect its contribution in Eqs.~\eqref{eq:effective fieldsx} and~\eqref{eq:effective fieldsy}. 
The single-mode description in the Hamiltonian~\eqref{eq:H_m} is justified if the cavity and drive fields are approximately constant across the magnet, such that only the homogeneously magnetized Kittel mode couples significantly to the cavity~\cite{Gonzalez-BallesteroPRL2020,Gonzalez-BallesteroPRB2020}.  
We remark that, as opposed to other quantum magnonics protocols~\cite{ElyasiPRB2020,YuanPRB2020}, the Kerr term is not essential for the physics discussed in this article. Here we include it for completeness since, as we will see below, one of our methods relies on driving the magnon to a highly populated state where the Kerr term can become non-negligible.

The second term in Eq.~\eqref{eq:intHamiltonian} is the cavity Hamiltonian, $\hat{H}_c=\hbar \omega_c \hat{a}^\dagger \hat{a}$. The third term in Eq.~\eqref{eq:intHamiltonian}  is the interaction between cavity and magnon, which is described by a Zeeman term. The Holstein-Primakoff expression for the Kittel-mode magnetization in the $z$-direction is given as~\cite{Gonzalez-BallesteroPRB2020,mycroftarxiv2026} 
\begin{align}
    \hat{M}_z\approx  M_S   -&(\hbar \gamma/V_m) \big[\sinh^2 (r) \nonumber \\&  +\cosh(2r)\hat{m}^\dagger \hat{m} + (\sinh(2r)/2) (\hat m^2+ \hat{m}^{\dagger 2}) \big].
\end{align}

Here $r$ is the ellipticity parameter, which is defined as 
\begin{align}
    r &=
\frac{1}{4}\ln\left(\frac{H_y}{H_x}\right) \, 
\end{align}
and is equal to zero for a spherical magnet.
Using this expression the Zeeman magnon-photon interaction term becomes 
\begin{align}\label{Hint}
    \hat{H}_\mathrm{int}=& -\int dV \, \hat{\mathbf{M}}(\mathbf{r}) \hat{\mathbf{B}}_c(\mathbf{r}) \nonumber \\
    =& -\hbar \Omega (\hat{a}^\dagger+\hat{a})+\hbar g (\hat{a}^\dagger+\hat{a})\hat{m}^\dagger \hat{m} \nonumber \\&+ \hbar g_2\left(\hat{a}^\dagger+\hat{a}\right)(\hat m^2+ \hat{m}^{\dagger 2})  \, . 
\end{align}
Here we defined the amplitude of the DC cavity drive $\Omega=B_\mathrm{zpf}V_m M_S/ \hbar - \sinh^2 (r) B_\mathrm{zpf} \gamma $ caused by the static magnetization, and the two types of magnon-photon coupling strengths $g=B_\mathrm{zpf}\gamma \cosh (2r)$ and $g_2=(B_\mathrm{zpf}\gamma \sinh (2r))/2$. The interaction Hamiltonian in Eq.~(\ref{Hint}) is different from the one usually found in cavity magnonics and will lead to fundamentally different dynamics.

Finally, the last term in Eq.~(\ref{eq:intHamiltonian}) is the  drive Hamiltonian, which includes both a magnon drive and a cavity drive, $\hat{H}_{\text{drive}}=\hat{H}_{\text{drive},m}+\hat{H}_{\text{drive},c}$. We assume the magnon drive stems from a transversal classical field
$\mathbf{B}_d(t) = -B_d [-\sin(\omega_{d,m} t + \phi)\mathbf{e}_x + \cos(\omega_{d,m} t+ \phi)\mathbf{e}_y]$, where $B_d$ is the amplitude, $\omega_{d,m}$ the drive frequency, and $\phi$ the phase. 
The magnon driving Hamiltonian thus reads
\begin{align}
    \hat{H}_{\mathrm{drive},m} &=
    -\int dV \, \hat{\mathbf{M}}(\mathbf{r}) \mathbf{B}_d(\mathbf{r},t) \nonumber \\
    &= i\hbar 
  [\mathcal{E}_m\hat{m}^\dagger e^{-i\omega_{d,m} t} - \mathcal{E}_m^*  \hat{m}e^{i\omega_{d,m} t} ]
\end{align}
where $\mathcal{E}_m= B_d  \sqrt{ (\gamma M_SV_m)/(2\hbar) } e^{-i\phi}$ is the drive amplitude. Notice here the form of the drive, which only consists of two terms. This simple form is the reason for having chosen a circularly polarized drive field. As for the cavity, we assume it is driven by an external field with frequency $\omega_{d,c}$ and driving strength $\mathcal{E}_c$,
\begin{align}
     \hat{H}_{\mathrm{drive},c} 
    &= i\hbar 
  [\mathcal{E}_c\hat{a}^\dagger e^{-i\omega_{d,c} t} - \mathcal{E}_c^*  \hat{a}e^{i\omega_{d,c} t} ] \, . 
\end{align}

Both magnon and cavity experience dissipation. We model these losses through the following quantum master equation for the system's density matrix $\hat \rho$,
\begin{align}
\dot{\hat{\rho}} &= -\frac{i}{\hbar} [\hat{H}_{S},\hat{\rho}] \nonumber +\kappa_m n_m^T\mathcal{D}[\hat m^\dagger] \hat \rho  + \kappa_m (1+n_m^T)\mathcal{D}[\hat m]  \hat \rho \nonumber \\&
     + \kappa_c n_c^T \mathcal{D}[\hat a^\dagger] \hat{\rho}
    +  \kappa_c (1+ n_c^T) \mathcal{D}[\hat a] \hat{\rho}  \, ,
\end{align}
where the thermal dissipators are given by 
\begin{align}
    \mathcal{D}[\hat{o}]\hat{\rho} = \hat o \hat \rho \hat o ^\dagger -\frac{1}{2} \hat o ^\dagger\hat o \hat \rho  -\frac{1}{2} \hat \rho \hat o ^\dagger\hat o \, .  
\end{align}
The cavity and magnon intensity decay rates are $\kappa_c$ and $\kappa_m$ respectively, and $n_c^T$ and $n_m^T$ describe the respective Bose-Einstein thermal occupation numbers $n_x^T=1/(e^{\hbar\omega_x/k_BT}-1)$ with $T$ the temperature. In the next sections we propose two approaches to exploit the unconventional interaction Eq.~\eqref{Hint} for magnon quantum state preparation.

\section{Approach 1: XX-coupling on a ferromagnetic sphere \label{sec:sphere}}

For this section we particularize to the special case of a ferromagnetic sphere in an undriven cavity, $\hat{H}_{\mathrm{drive},c} =0$. In this case $r=0$ and the interaction Hamiltonian~\eqref{Hint} reduces to 
\begin{align}
    \hat{H}_\mathrm{int}= -\hbar \Omega (\hat{a}^\dagger+\hat{a})+\hbar g (\hat{a}^\dagger+\hat{a})\hat{m}^\dagger \hat{m}   \, ,   
\end{align}
where now  $\Omega=B_\mathrm{zpf}V_m M_S/ \hbar $ and  $g=B_\mathrm{zpf}\gamma$.  This interaction is of a similar form as the radiation pressure Hamiltonian in optomechanics, with the magnon playing the role of the optical field. We will thus follow a similar linearization procedure ~\cite{AspelmeyerRevModPhys2014}.

\subsection{\label{sec:linearization}Linearized interaction beyond rotating-wave approximation}

\begin{figure}
    \centering
    \includegraphics[width=\columnwidth]{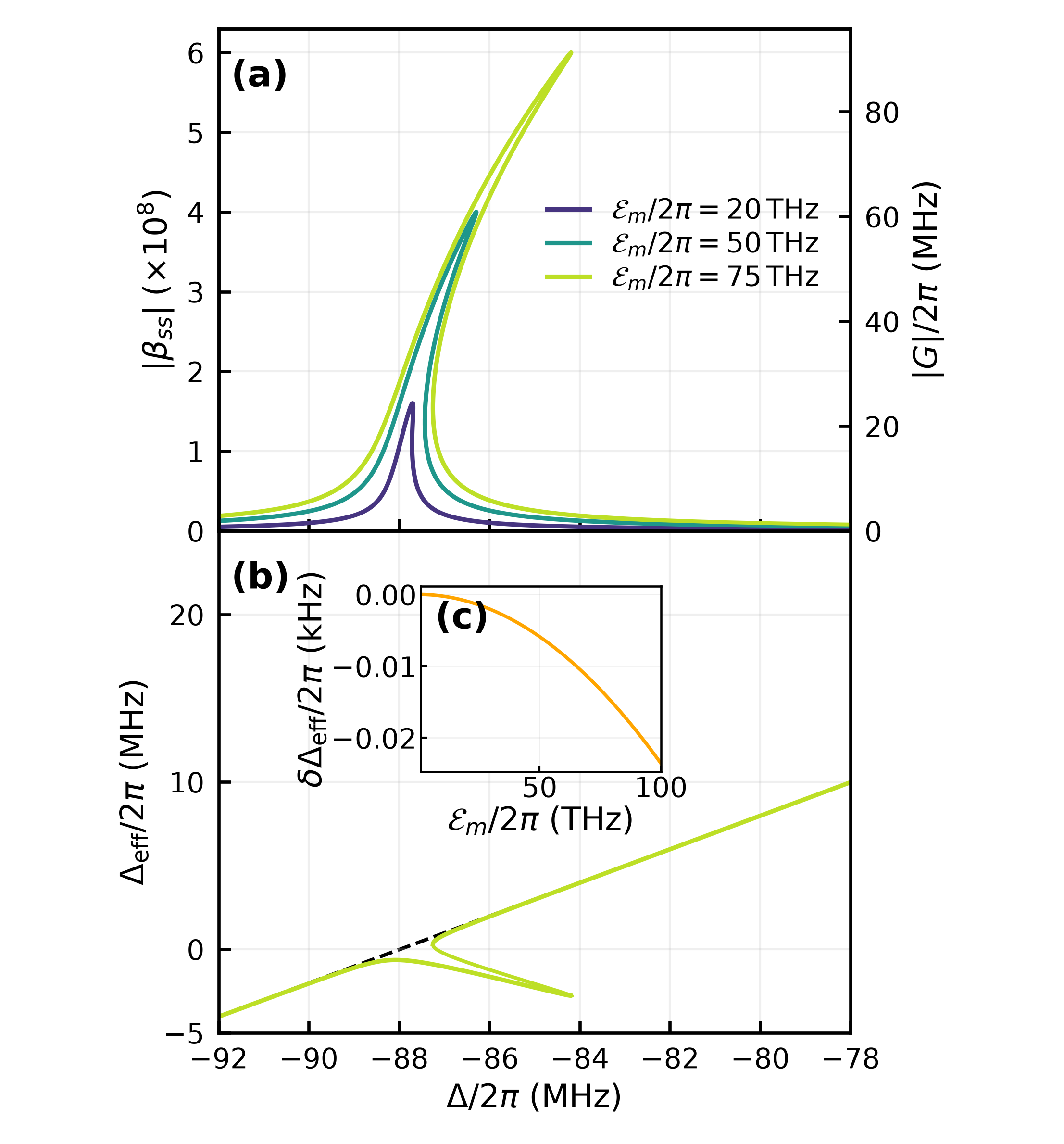}
    \caption{(a) Steady state coherent magnon amplitude $|\beta_{ss}|$ (left) and linearized coupling strength $G$ (right) as a function of bare magnon drive detuning $\Delta$ for different driving amplitudes $\mathcal{E}_m $ and for the parameters of Table ~\ref{tab:parameters_1}. 
    (b) Effective magnon detuning $\Delta_\mathrm{eff}$ as a function of bare magnon drive detuning $\Delta$ for driving amplitude $|\mathcal{E}_m|/2\pi=\SI{400}{\tera\hertz}$. The black dashed line indicates $\Delta_\mathrm{eff}=\Delta$ for comparison. 
    (c) Relative effective detuning $\delta\Delta_\mathrm{eff}=\Delta_\mathrm{eff}(\mathcal{E}_m=0)-\Delta_\mathrm{eff}(\mathcal{E}_m)$ as a function of driving amplitude $\mathcal{E}_m$ for $\Delta=0$.
     }
    \label{fig:poulation}
\end{figure}

 To linearize the Hamiltonian, we first transform our system into a frame rotating at the drive frequency, by applying the unitary $\hat{U}(t)=\exp{(i( \hat{m}^\dagger\hat{m})\omega_{d,m} t)}$. The transformed Hamiltonian becomes 
\begin{align}
    \hat{H}_S^I&=  \hbar  \omega_c \hat{a}^\dagger \hat{a} +\hbar \Delta \hat{m}^\dagger \hat{m} +   \hbar K \hat{m}^{\dagger 2} \hat{m}^2 \nonumber \\&+ \hbar g (\hat{a}+\hat{a}^\dagger)\hat{m}^\dagger \hat{m}  + i\hbar (\mathcal{E}_m\hat{m}^\dagger-\mathcal{E}_m^*\hat{m}) -\hbar \Omega (\hat{a}+ \hat{a}^\dagger) \, , 
\end{align}
where $\Delta=\omega_m-\omega_{d,m}$ is the magnon-drive detuning. The dissipators remain unchanged. 
Next, we split magnon and cavity modes into their respective coherent amplitudes and quantum fluctuations, $\hat{a}\to \alpha + \delta\hat{a}$, $\hat{m}\to \beta + \delta\hat{m}$, by applying a displacement transformation, $\hat D(t)
=\exp(\alpha(t) \hat a^\dagger +\beta(t) \hat m^\dagger- \mathrm{h.c.})$. Here $\alpha=\braket{\hat{a}}$ and $\beta=\braket{\hat{m}}$ are the classical mean values and thus $\delta \hat{a}$ and $\delta \hat{m}$ represent the quantum fluctuations. After this transformation, we obtain a similar master equation for the quantum fluctuations,
\begin{align}
\dot{\hat{\rho}}_\mathrm{fluc} &= -\frac{i}{\hbar} [\hat{H}_{S,\mathrm{fluc}},\hat{\rho}_\mathrm{fluc}] \nonumber \\&+\kappa_m n_m^T \mathcal{D}[\hat m^\dagger] \hat \rho_\mathrm{fluc}  + \kappa_m (1+n_m^T)\mathcal{D}[\hat m]  \hat \rho_\mathrm{fluc} \nonumber \\&
     + \kappa_c n_c^T \mathcal{D}[\hat a^\dagger] \hat{\rho}_\mathrm{fluc} 
    +  \kappa_c (1+ n_c^T) \mathcal{D}[\hat a] \hat{\rho}_\mathrm{fluc}  \, , \label{eq:mastereqlin}
\end{align}
now with a modified Hamiltonian given by
\begin{align}
    \hat{H}_{S,\mathrm{fluc}} &=  \hbar \omega_c \delta \hat{a}^\dagger \delta \hat{a} + \hbar \Delta_\mathrm{eff} \delta \hat{m}^\dagger \delta \hat{m} \nonumber \\
    &+ \hbar K ({\beta^*}^2\delta\hat{m}^2+\beta^2 \delta\hat m^{\dagger 2} ) \nonumber \\
    &+ \hbar  (G\delta \hat{a}^\dagger+G^*\delta \hat{a})(\delta \hat{m}^\dagger+ \delta \hat{m} ) \, .\label{eq:linHamiltonian}
\end{align}
Here $\Delta_{\mathrm{eff}}=\Delta + g(\alpha^* + \alpha)+ K(4|\beta|^2+1)$ is the effective detuning. The interaction term in this Hamiltonian is linear with an enhanced coupling strength $G=\beta g$. In deriving this Hamiltonian we have neglected small nonlinear terms of order $G/\beta$ and $K/\beta$. 
This is the standard linearization procedure, valid for $\sqrt{\braket{\delta \hat m^\dagger \delta \hat m}} \ll |\beta|$ ~\cite{AspelmeyerRevModPhys2014}. We remark that driving the system into a dynamically unstable regime, as we do below, can lead to the breakdown of this linearized picture. In the following we consider only parameter regimes where linearization remains valid, based on the validity bounds derived in App.~\ref{App: Validity}.
The classical amplitudes obey the following nonlinear equations of motion~\cite{AspelmeyerRevModPhys2014},
\begin{align}
    \dot{\alpha}=& -(i\omega_c + (\kappa_c/2)) \alpha -i g |\beta|^2 + i\Omega \, , \label{eq:coherentamplitudesalpha}\\
    \dot{\beta} =& -(i\Delta_\mathrm{eff} -2iK|\beta|^2+ (\kappa_m/2))\beta +\mathcal{E}_m \, ,\label{eq:coherentamplitudesbeta}
\end{align}
The Hamiltonian in Eq.~(\ref{eq:linHamiltonian}) has a similar form as the usual cavity magnonics Hamiltonian with one core difference: both the particle-conserving and particle-non-conserving terms, $\hat{a}^\dagger \hat{m}+\mathrm{h.c.}$ and $\hat{a}\hat{m}+\mathrm{h.c.}$ respectively, are equally relevant in the regime $|\Delta_\mathrm{eff}| \lesssim G$ and thus the latter cannot be dropped under a rotating-wave approximation. This can be used to generate quantum states as we will see below. To determine whether this regime $|\Delta_\mathrm{eff}| \lesssim G$ is reachable, let us study the rates $\Delta_\mathrm{eff}$ and $G$ separately. The two rates depend on the classical coherent amplitudes $\alpha(t)$ and $\beta(t)$ which are related non-trivially to each other, see Eqs.~(\ref{eq:coherentamplitudesalpha},~\ref{eq:coherentamplitudesbeta}). Hereafter we focus on the long time limit $t \gg 1/\min(\kappa_c,\kappa_m)$ where these amplitudes have reached a steady state and all master equation rates become time-independent. In this limit we can derive a  cubic equation for the steady-state classical amplitude squared, defined as $|\beta_{ss}|^2=n_m^C$:~\cite{AldanaPRA2013}
\begin{align}\label{eq:polynomialbeta}
     B^2 (n_m^{C})^3 - 2AB (n_m^{C})^2 + (A^2+(\kappa_m/2)^2) n_m^C - |\mathcal{E}_m|^2 = 0\, , 
\end{align}
where we define $A= \Delta+K  + (2g\omega_c\Omega/(\omega_c^2 + \kappa_c^2/4))$ and $B=2g^2\omega_c/(\omega_c^2 + \kappa_c^2/4)-2K$. The solutions of the above equation and the resulting enhanced coupling strength $G$ are shown in Fig.~\ref{fig:poulation} (a) for different driving strengths and detunings and for the parameters of Table~\ref{tab:parameters_1}. Note that drive amplitudes of hundreds of $\mathrm{THz}$ correspond to drive fields of only a few $ \mathrm{\mu T}$. As expected, for low drive strength $\mathcal{E}_m$ higher powers of $n_m^C$ in Eq.~\eqref{eq:polynomialbeta} are negligible and the occupation peaks at $A=0$, or equivalently at $\Delta \approx -K -(2g\omega_c\Omega/(\omega_c^2 + \kappa_c^2/4))$. The peak transitions from a Lorentzian peak at low drive, when nonlinearity has a weak influence, to a bistable regime at stronger drives. This is the typical nonlinear behavior observed in optomechanics and magnonics~\cite{AldanaPRA2013,YangPRRes2021,JiangNatComm2026}.  
Combining Eq.~\eqref{eq:coherentamplitudesalpha} with Eq.~\eqref{eq:coherentamplitudesbeta} , we can obtain an explicit expression for the effective detuning in the long time limit, 
\begin{align}
    \Delta_\mathrm{eff}= A - (B-2K)n_m^C \, . \label{eq:deltaeff} 
\end{align}
This expression is plotted in Fig. ~\ref{fig:poulation} (b) for the same range of detunings as in Fig.~\ref{fig:poulation}(a). Note that the behaviour is very linear, with only small deviations near the bistable regime. This is because the dominant term on the right hand side of Eq.~(\ref{eq:coherentamplitudesalpha}) is almost always $\Omega$, so the solution is very well approximated through the driven cavity one, $\alpha_{ss}\approx i\Omega/(i\omega_c+\kappa_c/2)$. 
In this regime the corrections to the true detuning $\Delta$ are very small and $\Delta_\mathrm{eff} \approx \Delta$ (dashed black line). Only when $\beta_{ss}$ takes very large values we get a deviation. One can also see this from Eq.~(\ref{eq:deltaeff}), where the last term only becomes relevant for large $n_m^C$. The detuning also does not depend strongly on the drive amplitude as shown in Fig.~\ref{fig:poulation}(c). In combination, both panels of  Fig.~\ref{fig:poulation}, as well as our analytical results, show that the regime $|\Delta_\mathrm{eff}|\lesssim G$ is reachable across a broad range of parameters, opening the door to quantum state preparation by dynamical instability. Hereafter we assume without loss of generality that $\beta_{ss}$ is real.
\begin{table}[b]
    \centering
    \begin{tabular}{l|l|l}
    \hline\hline
        Input parameters & & Value\\ \hline
        Cavity dimensions& $\{L_x,L_y,L_z\}$ & $\{25,3,13\}\, \mathrm{mm}$  \\
        YIG sphere radius & $ R_m$ & $1\,\mathrm{m m}$\\
        Saturation magnetization  & $M_S$ & $140\,\mathrm{kA\,m^{-1}}$ \\
       Bias field for the sphere & $B_0 $ & $0.3 \,  \mathrm{T}$  \\
        Gyromagnetic ratio & $\gamma/ 2\pi $ & $28\,\mathrm{GHz\, T^{-1} } $ 
        \\
        Anisotropy constant  & $K_1 $ & $-610 \,\mathrm{J\, m^{-3}} $ 
        \\
        Magnon decay rate  & $\kappa_m/2\pi$ & $0.25 \, \mathrm{MHz}$ \\
        Cavity decay rate & $\kappa_c/2\pi$ & $4.16 \, \mathrm{MHz}$  \\
    \hline\hline
        Derived parameters & & \\ \hline
        Cavity volume & $V_c$ & $ 975\, \mathrm{mm}^3$  \\
        Cavity $\mathrm{TE}_{1,201} $ mode frequency & $ \omega_c/2\pi$ & $16.65 \, \mathrm{GHz} $\\
        YIG sphere volume & $V_m$ & $4.189 \, \mathrm{mm}^3$\\
        Kittel mode frequency  & $\omega_m/2\pi$ & $8.4 \, \mathrm{GHz}$  \\
        Zero-point field amplitude & & \\ \quad for $\mathrm{TE}_{1,201}$-mode & $B_\mathrm{zpf}  $ & $5.43 \, \mathrm{pT}$ \\
        Dispersive magnon photon coupling & &  \\ \quad  strength for the sphere & $g/2\pi$ & $0.152 \, \mathrm{Hz} $\\
       $M_S$-induced cavity driving rate & $\Omega/2\pi$ & $4.8 \times 10^{18} \, \mathrm{Hz} $\\
       Kerr coefficient for the sphere & $K/2\pi$ & $-3.86 \,\mathrm{pHz} $\\
    \hline\hline
    \end{tabular}
    \caption{
    Set of typical system parameters used for figures and numerical calculations throughout this work. Cavity parameters, saturation magnetization, magnon decay rate are chosen similar to the ones reported in Refs.~\cite{Lachance-QuirionSciAdv2017,SerhaScieAdv2026} for an Yttrium-iron-garnet (YIG) sphere. 
    The cavity is assumed to be rectangular with dimensions, $V_c=L_x L_y L_z$. We assume the cavity operates at the $\mathrm{TE}_{1,201}$ mode. The zero-point field amplitude is $B_\mathrm{zpf}=(4\pi /L_x)\sqrt{\hbar/(\epsilon_0\omega_cV_c})$ with $\omega_c= \pi c \sqrt{(2/L_x)^2+ (1/L_z)^2}$. Also we assume the magnet is oriented such that the crystallographic axis $[100]$ is aligned along the $z$-axis. In this case the Kerr coefficient is $K=(K_1\gamma^2\hbar)/(M_S^2V_m)$ ~\cite{ZhangScieChiPhys2019}for a magnetocrystalline anisotropy constant $K_1$ ~\cite{HansenJoAP1974}. For the YIG ellipsoid the largest semiaxis is fixed to $R_m$, while the aspect ratio is varied. The static $B_0$-field is tuned so the Kittel mode frequency stays at $\omega_m/2\pi=8.4 \, \mathrm{GHz}$.
   \label{tab:parameters_1}}
\end{table}

\subsection{\label{sec:applic}Magnon squeezing by two-mode instability}
The particle non-conserving terms in~(\ref{eq:linHamiltonian}) can generate non-classicality just by time evolution~\cite{Walls2025}, specifically Gaussian quantum states~\cite{Serafini2023}. As an example on how to use this capacity for quantum magnonics we propose a method to squeeze the magnon mode via dynamical instability, adapted from a  protocol introduced in optomechanics~\cite{KusturaPRL2022}. Dynamically unstable regimes have been explored in continuum magnonics before, in the context of anti-magnons~\cite{HarmsAIP2024}. Here, our method is based on the fact that the linearized Hamiltonian in Eq.~(\ref{eq:linHamiltonian}) can become dynamically unstable. From the quantum master equation \eqref{eq:mastereqlin} one can derive a dynamical equation for the covariance matrix $V$ of the two-mode cavity-magnon system, which is defined in  App.~\ref{app: Var}. This equation reads
\begin{align}
    \dot{V}(t)=MV(t)+V(t)M^\dagger+D \label{eq:covariance}\, , 
\end{align}
where $M$ is the drift and $D$ the diffusion matrix, given explicitly in App.~\ref{app: Var}. 
Dynamical instability corresponds to the drift matrix having at least one eigenvalue $\lambda_+$ with positive real part.

If a conservative or weakly dissipative system is dynamically unstable at least one normal mode is amplified, leading to its quadrature variance growing unbounded~\cite{KusturaPRA2019}. 
Since, for harmonic oscillators at near-zero temperature, the product of the variances of a quadrature and of its canonical conjugate is fixed by Heisenberg uncertainty, the conjugate quadrature will unavoidably decrease below its zero-point value. Dynamical instability thus results in unbounded squeezing by definition. For a system of two coupled oscillators like our magnon-cavity system, the squeezed-antisqueezed quadratures correspond to collective magnon-polariton quadratures \cite{CaoPRB2015}. 
Magnon squeezing can be generated by tuning the system parameters such that the squeezed polariton mode is predominantly a magnon mode. In this regime the magnon mode is squeezed and its variance, rather than decrease unbounded, eventually saturates to a stationary squeezed value due to the cavity and magnon damping rates~\cite{KusturaPRL2022}. Squeezing reduces the variance of one magnetization component to $M_\mathrm{zpf}^22\mathrm {Var}_{m,\mathrm{min}}(t)$, where $M_\mathrm{zpf}=\sqrt{\hbar \gamma M_S/2V_m}$ is the zero-point magnetization describing the vacuum fluctuations~\cite{PanPRL2024}.  
The dimensionless variance which describes the amount of squeezing reads
\begin{align}
   \mathrm {Var}_{m,\mathrm{min}}(t)= \left(\frac{1}{2}+\braket{\delta\hat m^\dagger \delta\hat{m}}-|\braket{\delta\hat{m}^2}|\right) \, . 
   \label{eq:variancedef}
\end{align}
In the long-time limit, $2\Re\lambda_+ t\gg 1$, it can be calculated analytically as 
\begin{align}
 &\lim_{2 \Re{\lambda_+} t\gg1} \mathrm{Var}_{m,\min}\nonumber \\ = &- \sum_{j,k\neq +}\frac{(\mathbf r_{j_1}\mathbf r_{+_2}-\mathbf r_{+_1}\mathbf r_{j_2}) (\mathbf r_{k_1}\mathbf r_{+_2}-\mathbf r_{+_1}\mathbf r_{k_2})^*}{( \mathbf r_{+_1}^2 +\mathbf r_{+_2}^2)(\lambda_j+\lambda^*_k)}  
 \mathbf l_j^\dagger D \mathbf l_k \, ,
 \label{eq:variance} 
\end{align} 
where $\mathbf{l}_j$ and $\mathbf{r}_j$ ($j=1,2,3,+$) are the $j-$th left- and right- eigenvectors of the drift matrix, with the index $+$ denoting the one eigenvalue with positive real part and its corresponding eigenvectors. A state is squeezed if $\mathrm{Var}_{m,\mathrm{min}}<1/2$. 

\begin{figure}
    \centering    \includegraphics[width=1.0\linewidth]{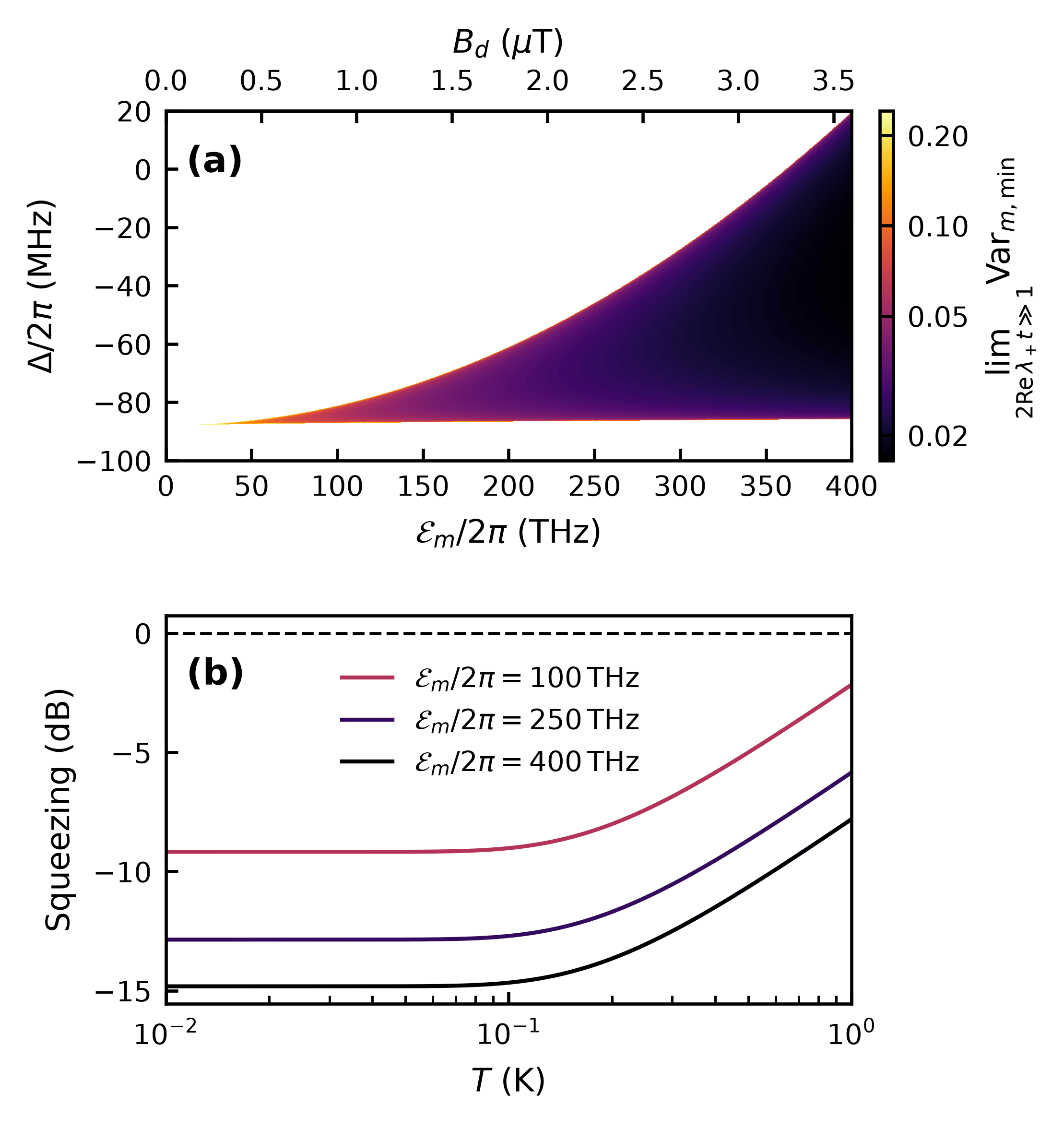}
    \caption{(a) Long-time limit squeezing at zero temperature, Eq.~\eqref{eq:variance}, as a function of bare magnon drive detuning $\Delta$ and driving amplitude $\mathcal{E}_m$, and for the parameters of Table~\ref{tab:parameters_1}. The white and coloured areas indicate the dynamically stable and unstable regions, respectively. Squeezing is plotted only in the unstable region where it is not bound by the $3 \, \mathrm{dB}$ limit. (b) Long-time limit squeezing at optimum detuning $\Delta=\Delta_\mathrm{opt}$ (see main text for details) as a function of temperature for different driving amplitudes. 
    }  
    \label{fig:variance}
\end{figure}

Figure~\ref{fig:variance} (a) shows the long-time dimensionless variance, Eq.~\eqref{eq:variance}, as a function of bare magnon-drive detuning $\Delta$ and driving strength $\mathcal{E}_m$ (lower axis) or corresponding drive magnetic field $B_d$ (upper axis), at zero temperature and for the parameters in Table~\ref{tab:parameters_1}. The instability region is confined to a finite detuning window for fixed driving strength. This can be understood from Fig.~\ref{fig:poulation}. The unstable branch corresponds to the unstable solution in the bistable regime, i.e. it only exists between the two turning points of the coherent amplitude $\beta_{ss}$. The lower turning point is predominantly determined by the frequency shift $\Delta \approx -K -(2g\omega_c\Omega/(\omega_c^2 + \kappa_c^2/4))$ at approximately $\Delta\approx-88 \,\mathrm{MHz}$ and depends only weakly on the driving strength. The upper turning point appears close to the maximum of the coherent amplitude $\beta_{ss}$, which scales approximately with $\mathcal{E}_m^2$. 
Since dynamical instability is characterized by an exponentially fast squeezing, its effect is very strong, resulting in dimensionless variances of the order $\mathrm{Var}_{m,\mathrm{min}}\sim 10^{-2}$ or, equivalently, magnetization variances $1.5$ orders of magnitude smaller than in the vacuum state. 
The dimensionless variance Eq.~\eqref{eq:variance} for fixed temperatures and driving strengths is minimized at finite values of $\Delta_\mathrm{eff}$, which can be numerically calculated and experimentally reached by selecting the right magnon-cavity detuning $\Delta$. We denote by $\Delta_\mathrm{opt}$ the optimal detuning that minimizes the dimensionless variance $\mathrm{Var}_{m,\mathrm{min}}$ for a given temperature and driving strength $\mathcal{E}_m$. In Fig.~\ref{fig:variance}(b) we show the magnon squeezing at $\Delta=\Delta_\mathrm{opt}$ as a function of temperature, quantified in decibels, $\mathrm{Squeezing}_{\rm dB}=10\log_{10}(\lim_{2\Re{\lambda_+}t\gg 1}2\mathrm{Var}_{m,\mathrm{min}})$.  
We observe strong squeezing in the range of  $-15 \, \mathrm{dB}$ up to  $0.1\, \mathrm{K}$ for a driving strength of $400 \, \mathrm{THz}$ for the parameters of Table~\ref{tab:parameters_1}.  Due to the strong effect of instability, the magnon can remain squeezed well above $T=1$K.
The   $-15\,   \mathrm{dB}$ level of magnon squeezing we predict in this work (Fig.~\ref{fig:variance}) is a much stronger variance reduction than in most current proposals in magnonics \cite{LiPRA2019,GuoPRA2023,HuangAnnalDPhys2023,WangJoPA2025,NouraPRA2024,Liuarxiv2026}. The improvement over approaches based on (effective) parametric terms~\cite{ZhouArxiv2022,HuangAnnalDPhys2023,BaiChiPhysB2026,mycroftarxiv2026},  which are intrinsically limited to $-3$ dB at best, is particularly pronounced. Despite our system parameters not being optimized -- e. g. the cavity parameters are modifications of reported experimental setups, -- the squeezing induced by magnon instability is significantly stronger than in the mechanical oscillator systems where this idea was first proposed~\cite{KusturaPRL2022}. This evidences the high potential of non-linear cavity-magnon interactions for quantum magnonics.

\section{Approach 2: effective parametric drive on a prolate ellipsoid \label{sec:ellipsoid} } 
The setup proposed in the previous section uses ferromagnetic spheres, which are readily fabricated, but requires driving the magnon directly. This is experimentally less convenient than driving the cavity, which is routinely done in cavity magnonics. 
In this section we propose a different setup where squeezing is instead achieved via cavity drive, by harnessing the three-wave mixing Hamiltonian arising in anisotropic magnets. This method thus complements the one in Sec.~\ref{sec:sphere}, allowing simpler driving schemes at the cost of more complex geometries. 
We explore a prolate ellipsoid with the long axis along the $x$-direction as proposed in Ref.~\onlinecite{mycroftarxiv2026}. The semi-axes are $( R_m,R_m/\chi, R_m/\chi)$ with aspect ratio $\chi>1$.
The demagnetization factors are given as 
\begin{align}
N_x &= \frac{1}{\chi^2-1} 
\left(\frac{\operatorname{atanh}(\sqrt{1-(1/\chi^2)})}{\sqrt{1-(1/\chi^{2})}}-1\right)\, ,\\
N_y &= N_z = \frac{1-N_x}{2}\, ,
\end{align}
so that the effective fields reduce to 
\begin{align}
    H_x &= B_0 + \mu_0(N_x - N_z ) M_S  \, ,\\
    H_y &= B_0 \, . 
\end{align}
In this case the ellipticity parameter $r$ is not equal to zero so we retain both types of couplings in the interaction term \eqref{Hint}. To harness the three-wave mixing term, the cavity is now driven, $\hat H_\mathrm{drive}= \hat H_{\mathrm{drive},c}$, and its frequency is tuned near resonance with twice the Kittel magnon frequency.

\subsection{Rotating-wave approximation and linearization \label{sec: RWA}}
We first eliminate the DC drive from the Hamiltonian \eqref{Hint} by performing a static cavity displacement through a displacement unitary $\hat D_\eta
= \exp(\eta \hat a^\dagger - \mathrm{h.c.})$, with  
\begin{align}
    \eta = \frac{\Omega}{\omega_c-(i\kappa_c/2)} \, . 
\end{align}
This unitary transforms the cavity operators as $\hat{a} \to \hat{b}+ \eta$.
After omitting the constant terms the transformed Hamiltonian reads 
\begin{align}
\hat{H}_{\mathrm{disp}}(t)= &
\hbar \omega_c \hat b^\dagger \hat b
+\hbar\tilde \omega_m \hat m^\dagger \hat m
+\hbar K \hat m^{\dagger 2} \hat m^2
\nonumber\\
&+\hbar g(\hat b+\hat b^\dagger)\hat m^\dagger \hat m
\nonumber\\
&+\hbar g_2(\hat b+\hat b^\dagger)
(\hat m^2+\hat m^{\dagger 2})
\nonumber\\
&+\hbar g_2(\eta+\eta^*)(\hat m^2+\hat m^{\dagger 2})
\nonumber\\
&+i\hbar\left(
\mathcal{E}_c \hat b^\dagger e^{-i\omega_{d,c} t}
-\mathcal{E}_c^*\hat b e^{i\omega_{d,c} t}
\right) \, , 
\label{eq:H_disp}
\end{align}
where $\tilde \omega_m=\omega_m+g(\eta + \eta^*)+K $ is the renormalized magnon frequency. We then transform to a rotating frame by applying the unitary $\hat{U}_2(t)=\exp\left[i\omega_{d,c} t \hat b^\dagger \hat b+i(\omega_{d,c} t/2)\hat m^\dagger \hat m\right]$, and fix the cavity bare and driving frequencies to fulfil the resonance condition $\omega_{d,c}=\omega_c=2\tilde \omega_m$. We then neglect the terms arising from the static shift $\eta$ and the dispersive coupling $g$ (second and fourth lines in Eq.~\eqref{eq:H_disp}) under a rotating-wave approximation. This approximation is valid provided that
\begin{align}
    g \braket{\hat{m}^\dagger\hat{m}} \sqrt{\braket{\hat{b}^\dagger \hat{b}}+1} \ll \omega_{d,c} \, , \label{eq:RWAval1} \\
    g_2 (\eta + \eta^*) \sqrt{(\braket{\hat{m}^\dagger\hat{m}}+1)(\braket{\hat{m}^\dagger\hat{m}}+2)} \ll \omega_{d,c} \, .\label{RWAval2}
\end{align}
This leads to a Hamiltonian
\begin{align}
    \hat{H}_{\mathrm{RWA}}
=&\hbar K \hat{m}^{\dagger 2} \hat{m}^2 +\hbar g_2(\hat{b}^\dagger \hat{m}^2+\hat{b}\hat m^{\dagger 2})
\nonumber\\
&+\hbar g_2\left(\hat{b}^\dagger\hat{m}^{\dagger 2}e^{i2\omega_{d,c} t}+\hat{b}\hat{m}^{ 2}e^{-i2\omega_{d,c} t}\right)\\&+i\hbar\left(
\mathcal{E}_c \hat b^\dagger
-\mathcal{E}_c^* \hat b
\right)\, . 
\end{align}
We proceed by neglecting the third term under a second rotating-wave approximation, valid under the condition 
\begin{align}\label{eq:RWAval3}
    g_2 \sqrt{(\braket{\hat{m}^\dagger\hat{m}}+1)(\braket{\hat{m}^\dagger\hat{m}}+2)} \sqrt{\braket{\hat{b}^\dagger \hat{b}}+1} \ll 2\omega_{d,c} \, .
\end{align}
The conditions \eqref{eq:RWAval1},\eqref{RWAval2} and \eqref{eq:RWAval3}  are fulfilled for all the results in this section. 
We then perform a second displacement transformation on the cavity operator $\hat{b} \to \delta \hat b + \alpha_d$ with  $\hat D_{\alpha_d} = \exp( \alpha_d\hat b^\dagger - \mathrm{h.c.})$, where the steady-state drive-induced cavity amplitude obeys $\alpha_d=2\mathcal{E}_c/\kappa_c 
\label{eq:alpha_evolution}$. 
Finally, we linearize the Hamiltonian by neglecting terms of  third or higher order in quantum fluctuations (see App.~\ref{App: Validity} for details and validity regimes of this approximation). 
The final Hamiltonian takes the form 
\begin{equation}
\hat{H}_{\mathrm{eff},m}=\hbar G_2 (\hat m^2+\hat m^{\dagger 2}) \, , 
\label{eq:H_magnonsqueezed}
\end{equation}
where we define the cavity-enhanced squeezing rate $G_2=g_2\alpha_d$ and assume, without loss of generality, that $\alpha_d$ is real. In this case, the cavity squeezing rate is much larger than any contribution from the Kerr term, i.e.,   $|K| |\braket{\hat m (t)^\dagger\hat m(t)}| \ll |g_2\alpha_d|$, so that the Kerr term can be safely neglected. 
We observe that the Hamiltonian \eqref{eq:H_magnonsqueezed} does not depend on the cavity operators $\delta \hat b$ and thus describes magnon fluctuations that are  decoupled -- to second order -- from the cavity ones.  The magnon dynamics is thus described by the single-mode master equation
\begin{align}
\dot{\hat{\rho}}_\mathrm{m} &= -\frac{i}{\hbar} [\hat{H}_{\mathrm{eff},m},\hat{\rho}_m] \nonumber \\&+\kappa_m n_m^T \mathcal{D}[\hat m^\dagger] \hat \rho_m  + \kappa_m (1+n_m^T)\mathcal{D}[\hat m]  \hat \rho_m   \, . \label{eq:mastereqmagnon}
\end{align}
with $\hat{\rho}_m$ the magnon density matrix. This equation describes a lossy oscillator with squeezing Hamiltonian and thus enables preparing squeezed magnon states in a similar fashion as in Sec.~\ref{sec:sphere}.

\subsection{Magnon squeezing by single-mode instability \label{sec: single mode squeezing}}
The effective magnon Hamiltonian Eq.~(\ref{eq:H_magnonsqueezed}) is the same as the one obtained for a magnon driven parametrically by a classical field, which has been proposed as a route to prepare squeezed states\cite{mycroftarxiv2026}. Previous proposals, however, focus on stable dynamics and thus enable to reach at most $-3$dB squeezing. Instability enables overcoming this limitation. The magnon drift matrix $M_m$ is obtained by deriving the dynamics of magnon expectation values from Eq.~\eqref{eq:mastereqmagnon}, and is given in App.~\ref{app: Var}. The eigenvalues of the drift matrix $M_m$ are
\begin{align}
   \lambda_{m,\pm} = -\kappa_m/2 \pm 2G_2 \, ,
\end{align}
and thus the magnon system is dynamically unstable for $q>1$, where we have defined the instability parameter $q= 4G_2/\kappa_m$. The onset of instability corresponds to the squeezing rate overcoming the magnon damping.
Since in this case the system is single-mode, the minimum variance in the long-time limit has a simple analytical expression (See App.~\ref{app: Var}),
\begin{align}
    \lim_{2 \Re{\lambda_{m,+}} t\gg1} \mathrm{Var}_{m,\min}  = (n_m^T +1/2) / (1+q) \, .  
    \label{varianceellipsoid}
\end{align}
This expression holds for both the stable and unstable regime.

\begin{figure}
    \centering    \includegraphics[width=1.0\linewidth]{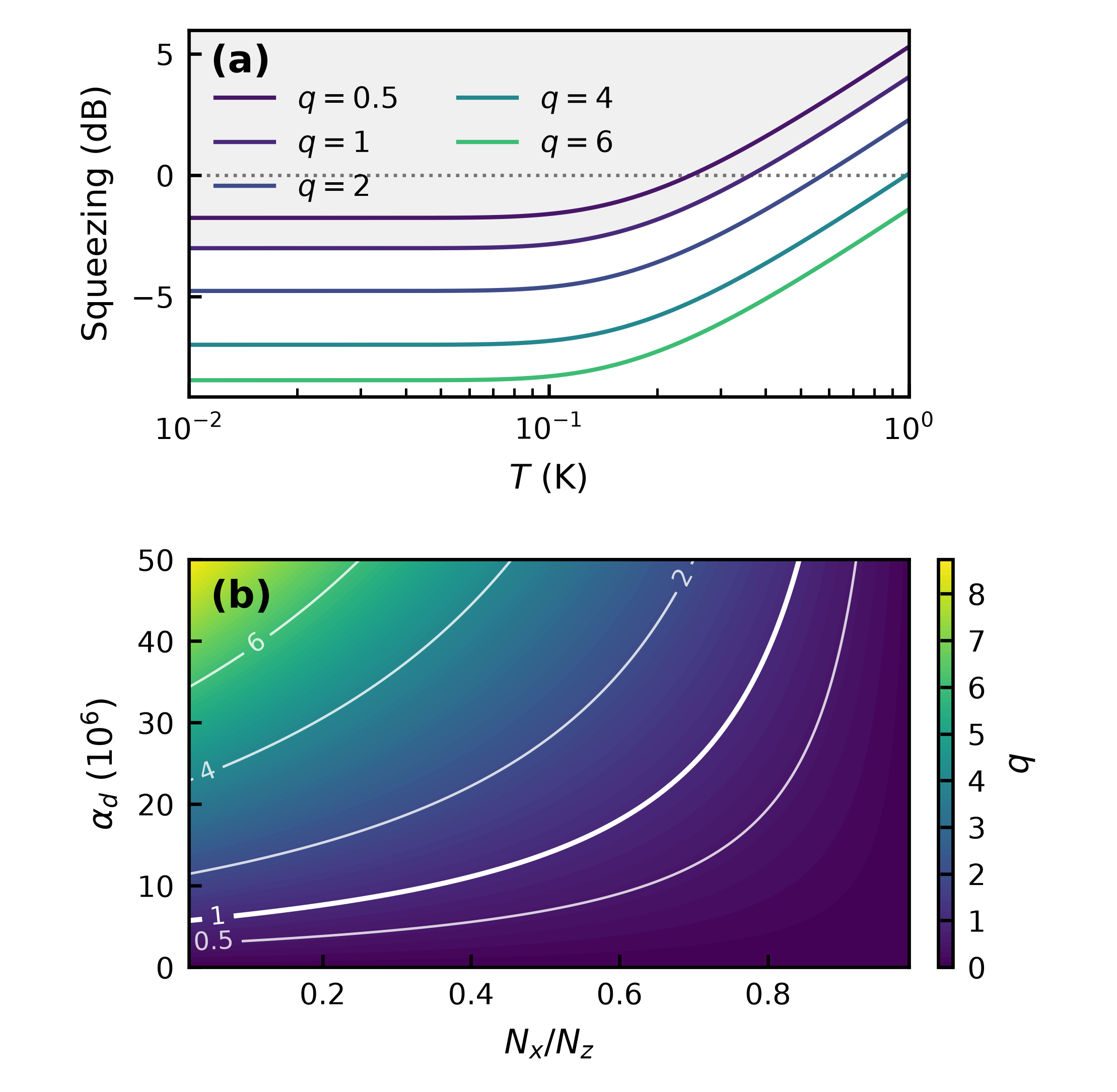}
    \caption{(a) Magnon squeezing in the long-time limit, Eq.~\eqref{varianceellipsoid}, as a function of temperature for different values of the instability parameter $q$, and for the parameters of Table~\ref{tab:parameters_1}. The region shaded in grey marks the dynamically stable regime $q\le 1$. 
    (b) Instability parameter $q$ as a function of drive-induced coherent cavity amplitude and demagnetization-factor ratio of the prolate ellipsoid. The thick white line marks the instability threshold. 
}
    \label{fig:squeezing_ellipsoid}
\end{figure}

The degree of magnon squeezing in decibels, computed from the variance Eq.~\eqref{varianceellipsoid}, is shown in Fig.~\ref{fig:squeezing_ellipsoid}(a) as a function of temperature for different instability parameters $q$ and the parameters of Table~\ref{tab:parameters_1}. 
Driving the magnon further into the dynamically unstable regime results in stronger squeezing, and allows realizing squeezed states at increasingly higher temperatures. For $q=6$, squeezing reaches $-8.45 \, \mathrm{dB}$ below $\sim 100$mK, and the magnon remains squeezed even at relatively high temperatures (above $1$K). 

These values of $q$ are reachable in current experiments, as we show in  Fig.~\ref{fig:squeezing_ellipsoid}(b). Here, we display the instability parameter $q$ as a function of the drive-induced coherent cavity amplitude $\alpha_d$ -- whose square quantifies the classical occupation of the resonant cavity field $n_c^C=\vert \alpha_d\vert^2$ -- and the aspect ratio of the ellipsoid quantified by the ratio between demagnetizing factors.  Because the cavity acts as a source of parametric driving, a more anisotropic magnet can reach instability at lower cavity amplitude  $\alpha_d$. For the parameters of Table~\ref{tab:parameters_1} a value $q=6$ can be achieved for $\alpha_d\approx 46\times 10^6$ and $N_x\approx0.2 N_z$, which corresponds to an ellipsoid physical aspect ratio $\chi\approx 3.5$. For even more anisotropic samples $N_x/N_z \to 0$ the plot shows even higher numbers of $q$ are reachable. This suggests that very strongly squeezed states could be prepared in magnetic structures such as thin films or waveguides \cite{HeinzAPL2021}. 

\section{Conclusions and Outlook \label{sec:outlook}}

We have described theoretically the longitudinal regime of cavity magnonics, where cavity and bias magnetic fields are aligned parallel to each other. The resulting intrinsic non-linear magnon-photon interaction gives rise to new dynamically relevant terms -- single- and two-mode squeezing terms -- which enable the preparation of magnon non-classical states in current cavity magnonics setups, without the need for auxiliary components such as qubits. We have explored the possibility of generating squeezing of magnons exploiting the dynamically unstable regime that these particle-non-conserving terms allow reaching.
For simple test geometries, we predict strong squeezing that survives at few-Kelvin temperatures.
Our work establishes for the first time nonlinear cavity-magnon coupling and dynamical instability as new resources for cavity quantum magnonics.

In practice, and beyond our proof-of-principle results, the experimental implementation of our protocols will likely require more refined setups and geometries. For instance, in the case of strong magnon drive in Sec.~\ref{sec:sphere}, exchange-dominated geometries (e.g. nanoconduits or stripes) will enable to avoid potential Suhl instabilities of the Kittel mode. Similarly, for the protocols in Sec.~\ref{sec:ellipsoid}, high-asymmetry samples ($N_x\ll N_z$) such as specially engineered thin films would also be preferable, in order to raise the parametric instability threshold of higher-order magnon modes. This would largely prevent unwanted Kittel mode broadening and drive saturation, and  ease the requirements to reach the unstable dynamical regime for the Kittel mode. Controlled switches to unstable dynamics could also be implemented from pulsed drive schemes. All these particularizations are left for future work.

Future extensions of this work involve developing new quantum state preparation protocols, for instance instability\-/induced entangled states between cavity and magnon modes~\cite{Yuarxiv2026}, or between magnons modes in two different magnets placed inside the same cavity~\cite{mycroftarxiv2026}. A second future prospect is to explore the capability of the strongly squeezed states obtained in this work for magnetic field sensing with quantum advantage~\cite{WinelandPRA1994}. We consider this a promising perspective since the $-15$ dB of squeezing we predict without any parameter optimization is already close to  the largest levels of spin squeezing reported in atomic physics, around $-20$ dB in diluted atomic gases~\cite{HostenNature2016}.
The combination of nonlinear magnon\-/photon interaction and dynamical instability\-/based protocols thus emerges as a powerful tool not only for magnonics but to explore the limits of squeezing and sensing in spin systems across quantum platforms.

\section*{Data Availability Statement}
Data sharing is not applicable to this article as no new data were created or analyzed in this study.

\appendix
\section{Derivation of the minimal variance \label{app: Var}}
In this Appendix we compute the minimum magnon variances, Eqs.~\eqref{eq:variance} and \eqref{varianceellipsoid}.

\subsection{Minimum variance for the sphere}

For the system described in Sec.~\ref{sec:sphere}, we define the magnon and cavity quadratures 
\begin{align}
    \hat{Q}_m &  = \frac{\hat{m} + \hat{m}^\dagger}{\sqrt{2}} \, ,  \\
    \hat{P}_m &  = \frac{\hat{m}- \hat{m}^\dagger}{i\sqrt{2}} \, , \\
     \hat{Q}_c &  = \frac{\hat{a} + \hat{a}^\dagger}{\sqrt{2}} \, ,  \\
    \hat{P}_c &  = \frac{\hat{a}- \hat{a}^\dagger}{i\sqrt{2}} \, . 
\end{align}
and the quadrature vector $\hat{R}=(\hat{Q}_m,\hat{P}_m, \hat Q_c , \hat P_c$). The covariance matrix $V(t)$ of the quadratures has components $V_{ij}=(\braket{\hat R_i\hat R_j+\hat R_j\hat R_i}-\braket{\hat R_i}\braket{\hat{R}_j})/2$. 
Starting from the master equation of the coupled magnon-cavity system we can write the differential equation for the covariance matrix Eq. \eqref{eq:covariance} with a drift matrix $M$ and a diffusion matrix $D$ given explicitly below. The solution to this equation is 
\begin{align}
    V(t) = e^{Mt}V(0) e^{M^\dagger t} + \int_0^t ds\,e^{Ms}D e^{M^\dagger s} \label{eq:covint}\, .
\end{align}
Using the spectral decomposition of $M$,
\begin{align}
    e^{Mt} = \sum_{j=1}^4 e^{\lambda_jt} \mathbf{r}_j  \mathbf{l}_j^\dagger \, , 
\end{align}
with $\lambda_j$ the eigenvalues and $l_j,r_j$ the left and right eigenvectors of $M$, we can express the covariance matrix of Eq.~\eqref{eq:covint} explicitly as
\begin{align}
    V(t) = \sum_{j,k=1}^4 C_{jk}(t) \mathbf{r}_j \mathbf{r}_k^\dagger \, , 
    \label{Vexplicit}
\end{align}
where 
\begin{align}
    C_{jk}(t)= e^{(\lambda_j+\lambda^*_k)t} \mathbf{l}_j^\dagger V(0) \mathbf{l}_k + \frac{e^{(\lambda_j+\lambda^*_k)t} -1}{(\lambda_j+\lambda^*_k)} \mathbf{l}_j^\dagger D \mathbf{l}_k \, . 
\end{align}

To compute the minimum variance, we define a general phase-space magnon quadrature 
\begin{align}
    \hat{X}_{m,\theta}= \cos \theta \hat{Q}_m - \sin \theta \hat P_m\, , 
\end{align}
labelled by the angle $\theta$.
The variance of this quadrature is
\begin{align}
    \mathrm{Var}(\hat{X}_{m,\theta})= V_{11} \cos^2\theta + V_{22}\sin^2\theta -2V_{12}\sin\theta \cos \theta \, . 
    \label{varminradical}
\end{align}
Minimizing over the phase-space angle $\theta $ we obtain the minimal  variance
\begin{align}
    \mathrm{Var}&_{m,\min}(t)\nonumber \\&= \frac{V_{11}(t)+V_{22}(t)}{2} - \sqrt{\left(\frac{V_{11}(t)-V_{22}(t)}{2}\right)^2+|V_{12}(t)|^2} \label{eq:MinVar}
\end{align}
or, written as a rationalized form,
\begin{align}
    \mathrm{Var}&_{m,\min}(t)\nonumber \\&= \frac{2(V_{11}(t)V_{22}(t)-|V_{12}(t)|^2)}{V_{11}(t)+V_{22}(t)+ \sqrt{(V_{11}(t)-V_{22}(t))^2 + 4 |V_{12}(t)|^2}} \, . 
    \label{appVarmin}
\end{align}
By explicitly introducing the explicit solution Eq.~\eqref{Vexplicit}, the numerator can be simplified to 
\begin{align}
   2&(V_{11}(t)V_{22}(t)-|V_{12}(t)|^2) = \nonumber \\&\sum_{j,k,l,m}(\mathbf r_{j_1}\mathbf r_{l_2}-\mathbf r_{l_1}\mathbf r_{j_2}) (\mathbf r_{k_1}\mathbf r_{m_2}-\mathbf r_{m_1} \mathbf r_{k_2})^* C_{jk}(t) C_{lm}(t) \, . 
\end{align}
For the parameters used in this work, in the unstable regime there is exactly one eigenvalue with positive real part. We denote this eigenvalue by $\lambda_+$ and the corresponding eigenvectors by $r_+$ and $l_+$. The numerator can be split into a term proportional to the covariance element $C_{++}$, which will diverge and thus dominate at long times, and the remaining terms, which we group under the symbol $R(t)$: 
\begin{align}
      2&( V_{11}(t)V_{22}(t)-|V_{12}(t)|^2)\nonumber  \\=& 2C_{++}(t)\sum_{j,k\neq +}(\mathbf r_{j_1} \mathbf r_{+_2}-\mathbf r_{+_1}\mathbf r_{j_2}) (\mathbf r_{k_1}\mathbf r_{+_2}-\mathbf r_{+_1}\mathbf r_{k_2})^* C_{jk}(t)\nonumber  \\&+ R(t) \, . 
\end{align}
We can now take the long time limit $2 \Re{\lambda_+} t \gg 1$, 
\begin{align}
      &2\lim_{2 \Re{\lambda_+} t\gg1}\frac{( V_{11}(t)V_{22}(t)-|V_{12}(t)|^2)}{C_{++}}\nonumber  \\ 
      &=- 2\sum_{j,k\neq +}  \frac{(\mathbf r_{j_1} \mathbf r_{+_2}-\mathbf r_{+_1}\mathbf r_{j_2}) (\mathbf r_{k_1}\mathbf r_{+_2}-\mathbf r_{+_1}\mathbf r_{k_2})^* }{(\lambda_j+\lambda^*_k)} \mathbf l_j^\dagger D \mathbf l_k
      \, . 
\end{align}
We proceed in the same way with the denominator of Eq.~\eqref{appVarmin}, obtaining
\begin{align}
   \lim_{2 \Re{\lambda_+} t\gg1}& \frac{V_{11}(t)+V_{22}(t)+ \sqrt{(V_{11}(t)-V_{22}(t))^2 + 4 |V_{12}(t)|^2}}{C_{++}(t)}\nonumber \\&= 2
  ( \mathbf r_{+_1}^2 + \mathbf r_{+_2}^2) \, . 
\end{align}
Taking the ratio of the above two equations we obtain the value of the long-time  minimal variance, which is finite and given by Eq.~\eqref{eq:variance}  in the main text.

We compute the variance Eq.~\eqref{eq:variance} directly from the drift and diffusion matrices, which read
\begin{align}
    M=\begin{pmatrix}
        -\kappa_m/2 & \Delta_\mathrm{eff,-} & 0 & 0 \\
        - \Delta_\mathrm{eff,+} & -\kappa_m/2 & -2G & 0 \\
        0 & 0 & -\kappa_c/2 & \omega_c \\
        -2G & 0 & -\omega_c & -\kappa_c/2
    \end{pmatrix} \, , 
\end{align}
with $\Delta_\mathrm{eff,\pm}=\Delta_\mathrm{eff}\pm 2K\beta_{ss}^2$, and 
\begin{align}
    D = \mathrm{diag}\bigg(\kappa_m(n_m^T+\frac{1}{2}),\kappa_m(n_m^T+\frac{1}{2}) ,\nonumber \\\kappa_c(n_c^T+\frac{1}{2}),\kappa_c(n_c^T+\frac{1}{2})\bigg) \, . 
\end{align}
The eigenvalues $\lambda_j$ of $M$ are determined by solving the characteristic polynomial equation
\begin{align}
    [(\lambda_j+\frac{\kappa_m}{2})^2+\Delta_\mathrm{eff,-}\Delta_\mathrm{eff,+}] &[(\lambda_j+\frac{\kappa_c} {2})^2+\omega_c^2] \nonumber \\&-4G^2 \Delta_\mathrm{eff,-}\omega_c =0 \, , 
\end{align}
and are calculated numerically.
The right eigenvectors are given as 
\begin{align}
    \mathbf{r}_j &= \begin{pmatrix}
        \Delta_\mathrm{eff,-} [(\lambda_j+\frac{\kappa_c}{2})^2-\omega_c^2]
        \\ (\lambda_j + \frac{\kappa_m}{2}) [(\lambda_j+\frac{\kappa_c}{2})^2-\omega_c^2]\\- 2G \Delta_\mathrm{eff,-}\omega_c \\
        - 2G \Delta_\mathrm{eff,-}(\lambda_j + \frac{\kappa_c}{2})
    \end{pmatrix} \, ,
\end{align}
and the corresponding normalized left eigenvectors are 
\begin{align}
    \mathbf{l}_j^\dagger&= \frac{1}{2r_{j1}r_{j2}+2r_{j3}r_{j4}}\begin{pmatrix}
        r_{j2} \\ r_{j1} \\ r_{j4} \\ r_{j3}
    \end{pmatrix} \, . 
\end{align}

\subsection{Minimum variance for the ellipsoid}

For the case of the prolate ellipsoid Eq.~\eqref{eq:H_magnonsqueezed} the magnon is uncoupled from the cavity fluctuations, so the problem becomes simpler. Specifically, the drift and diffusion matrices are now $2\times 2$ and read
\begin{align}
    M_m=\begin{pmatrix}
        -\kappa_m/2 &   -2G_2 \\
        -2G_2 & -\kappa_m/2  \\
    \end{pmatrix} \, , 
\end{align}
and
\begin{align}
    D_m = \mathrm{diag}\bigg(\kappa_m(n_m^T+\frac{1}{2}),\kappa_m(n_m^T+\frac{1}{2})\bigg) \, . 
\end{align}
The eigenvalues of $M_m$ read $\lambda_{m,\pm} = -\kappa_m/2 \pm 2G_2$. The minimum covariance matrix is still given by Eq.~\eqref{eq:MinVar}, but 
due to the symmetry $V_{11}=V_{22}$ this expression reduces to
\begin{align}
    \mathrm{Var}_{m,\min}(t)=& V_{11}(t) - |V_{12}(t)| \nonumber \\
    =&   \mathrm{Var}_{m,\mathrm{min}}(0) e^{2\lambda_{m,-} t}
   \\&+  \frac{\kappa_m(n_m^T +1/2)} {2 \lambda_{m,-}} (e^{2\lambda_{m,-}t}-1) \, . 
\end{align}
In the long time limit this reduces to Eq.~\eqref{varianceellipsoid} in the main text.

\section{Estimated self-consistency times for the validity of the linearization procedures \label{App: Validity}}

In this Appendix we provide validity conditions for the linearization procedures undertaken in Secs.~\ref{sec:sphere} and \ref{sec:ellipsoid}, where we have neglected terms containing third or higher order powers of quantum fluctuation operators.
The resulting times are interpreted as perturbative self-consistency estimates, rather than rigorous bounds on the difference between the full and effective dynamics.

\subsection{Dispersive interaction (Sec.~\ref{sec:sphere})}
For the dispersive interaction on a magnetic sphere, we have neglected a term 
\begin{align}
    -\hbar g \delta \hat m^\dagger \delta \hat  m (\hat a + \hat a^\dagger ) \, 
\end{align}
in the Hamiltonian.
Comparing the retained bilinear and neglected cubic terms shows that this approximation is valid provided that 
\begin{align}
    \varepsilon = \sqrt{\braket{\delta \hat m^\dagger \delta \hat m}} / |\beta_{ss}|\ll 1 \, . 
    \label{eq:valid}
\end{align}
This is the standard optomechanical linearization criterion. We evaluate $\varepsilon(t)$ from the covariance matrix as
\begin{align}\label{epsilon}
    \epsilon(t)= \sqrt{\frac{V_{11}(t)+V_{22}(t)-1}{2|\beta_{ss}|^2}} . 
\end{align}
This quantity is a growing function of time, so that the linearization approximation will break down after a certain validity time $t_\mathrm{val}$. We define this time as $\varepsilon(t_\mathrm{val}) = 0.1$ and approximate it numerically by computing Eq.~\eqref{epsilon} using the state predicted by Eq.~\eqref{eq:mastereqlin}. Through this procedure we have confirmed that the long-time limit of the variance Eq.~\eqref{eq:variance} is reached  before $t_\mathrm{val}$, and thus that the results obtained in Fig.~\ref{fig:variance} using the linearized Hamiltonian are valid. 

In deriving the Hamiltonian we have also neglected  terms 
\begin{align}
    \hbar K (\delta \hat m^{\dagger 2} \delta \hat m^2 + 2 \beta_{ss}^* \delta \hat m^\dagger \delta \hat m^2 +  2 \beta_{ss} \delta \hat m^{\dagger 2} \delta \hat m) \, . 
\end{align}
This approximation is valid if the neglected terms are small compared to the retained Kerr interactions: 
\begin{align}
      (  2 \beta_{ss}^* \delta \hat m^\dagger \delta \hat m^2 +  2 \beta_{ss} \delta \hat m^{\dagger 2} \delta \hat m) \ll  (\beta_{ss}^2 \delta \hat m^{\dagger 2}  +   \beta_{ss}^{* ^2} \delta \hat m^2) \, , \\
    \delta \hat m^{\dagger 2} \delta \hat m^2 \ll (\beta_{ss}^2 \delta \hat m^{\dagger 2}  +   \beta_{ss}^{* ^2} \delta \hat m^2) \, . 
\end{align}
These conditions are automatically fulfilled if the linearization criterion Eq.~\eqref{eq:valid} holds. 

\subsection{Three-wave mixing (Sec.~\ref{sec:ellipsoid})}
In deriving the Hamiltonian \eqref{eq:H_magnonsqueezed} we have neglected terms 
\begin{align}
        \hbar g_2 (\delta \hat b^\dagger \hat m^2 + \delta \hat b \hat m^{\dagger 2}) \, , 
\end{align}
while retaining 
\begin{align}
    \hbar g_2 \alpha_d ( \hat m^2 +  \hat m^{\dagger 2})  \, .
\end{align}
Through comparing the characteristic amplitudes of these terms we obtain the following condition for the validity of this approximation
\begin{align}
    \sqrt{\braket{\delta \hat b^\dagger \delta \hat b}}\ll |\alpha_d| \, . 
\end{align}
We can evaluate the left side by deriving the Langevin equation of the cavity fluctuation operator before the approximation, where thermal cavity noise is omitted as  $n_c^T\ll |\alpha_d|^2$ for all parameters under study:  \begin{align}
    \braket{\delta \hat b^\dagger \delta \hat b} &\approx  |g_2|^2 \int_0^t dv  \int_0^t du \, e^{-\kappa_c(2t-u-v)/2} \braket{\hat{m}^{\dagger 2}(u) \hat{m}^2(v)} \nonumber \\&\leq  |g_2|^2  \left(\int_0^t du \, e^{-\kappa_c(t-u)/2} \sqrt{\braket{\hat{m}^{\dagger 2}(u) \hat{m}^2(u)} }\right)^2 \,. 
\end{align}
Here we have used Cauchy--Schwarz inequality to bound the expression. We evaluate $\braket{\hat{m}^{\dagger 2}(u) \hat{m}^2(u)}$ using  Wick's theorem and assuming the magnon state is Gaussian,
\begin{align}
  \braket{\hat{m}^{\dagger 2}(t) \hat{m}^2(t)}  =  2(\braket{\hat m^\dagger (t)\hat m(t)})^2 + \vert\braket{\hat m (t)\hat m(t)}\vert^2 \, . 
\end{align}
This expression can be evaluated from our covariance matrix solutions. We obtain as a condition for the approximation to be valid 
\begin{align}
   \epsilon_2(t)= &(|g_2|   \int_0^t du \, e^{-\kappa_c(t-u)/2} \nonumber \\&\sqrt{2(\braket{\hat m^\dagger (u)\hat m(u)})^2 + |\braket{\hat m (u)\hat m(u)}|^2  }/|\alpha_d| )\ll 1 \, .  
\end{align}
As described in the previous section we define a time where this linearization breaks down as $\varepsilon_2(t_\mathrm{val,2}) = 0.1$.
Similarly, in the equation of motion for the coherent cavity amplitude we have neglected magnon back-action terms 
\begin{align}
    -ig_2 \int_0^t du\, e^{-\kappa_c(t-u)/2} (\braket{\hat m (u)\hat m(u)})   \, .
\end{align}
This is valid if this contribution to the cavity amplitude is small 
\begin{align}
    \epsilon_3(t)=\frac{ |g_2| \int_0^t du\, e^{-\kappa_c(t-u)/2} |(\braket{\hat m (u)\hat m(u)})|  }{|\alpha_d|} \ll 1 \, . 
\end{align}
We observe that this condition is automatically satisfied for all times $t\leq t_\mathrm{val,2}$.  

Finally, we have in our derivation of the effective Hamiltonian also neglected the Kerr term 
\begin{align}
    \hbar K \hat m^{\dagger 2} \hat m^2 \, .
\end{align}
Comparing it to the retained terms shows that this is valid under the condition 
\begin{align}
   \epsilon_4(t)  = \frac{|K| |\braket{\hat m (t)^\dagger\hat m(t)}|}{ |g_2\alpha_d|} \ll 1 \, , 
\end{align}
allowing us to define a validity time $t_\mathrm{val,3}$. 

All validity times derived in this section can be estimated numerically by evaluating the state predicted by Eq.~\eqref{eq:mastereqmagnon}. By this procedure we have confirmed that, for the parameters used in this work, the RWA will break down before our linearization becomes invalid -- i.e. before any of the times $t_{\text{val},2}$, $t_{\text{val},3}$. In addition, we confirm that the breakdown of the RWA (Eqs.~\eqref{eq:RWAval1},\eqref{RWAval2} and \eqref{eq:RWAval3} in the main text) occurs at times after the  long-time limit of the variance has been reached. These calculations thus confirm the validity of the results in this work.

\nocite{*}
\bibliography{lit}

\end{document}